\documentclass[a4paper,UKenglish,cleveref,autoref]{lipics-v2021}
\hideLIPIcs
\nolinenumbers

\usepackage{booktabs}
\usepackage{array}
\usepackage{tikz}
\usepackage{pgfplots}
\pgfplotsset{compat=1.18}
\usetikzlibrary{arrows.meta, decorations.pathreplacing}

\newcommand{\N}{\mathbb{N}}
\newcommand{\Z}{\mathbb{Z}}
\newcommand{\Q}{\mathbb{Q}}
\newcommand{\R}{\mathbb{R}}
\newcommand{\Rmax}{\R_{\max}}
\newcommand{\len}{\ell}
\newcommand{\add}{\mathsf{add}}
\newcommand{\sub}{\mathsf{sub}}
\newcommand{\nop}{\mathsf{nop}}
\newcommand{\test}{\mathsf{test}}
\newcommand{\cu}{\mathrm{cur}}
\newcommand{\lean}[1]{\texttt{#1}}
\newcommand{\formal}[1]{\unskip\nobreak\hfill\penalty50\hskip1em\hbox{}\nobreak\hfill
  \mbox{\upshape\footnotesize\textsf{Lean:} \lean{#1}}}

\newcommand{\exLocsWord}{six}

\title{Positivity Is Undecidable for Polynomial Maps}

\author{Marcel Moosbrugger}{Kugelblitz, Vienna, Austria}{}{}{}
\authorrunning{M. Moosbrugger}
\Copyright{Marcel Moosbrugger}

\begin{document}
\maketitle

\begin{abstract}
We show that the Positivity problem is undecidable for polynomial maps, or equivalently for
polynomial recursive sequences, even over the integers. The proof is a reduction from the halting
problem of two-counter machines: from a machine and a configuration we construct a polynomial map
and an initial point such that the machine halts if and only if one coordinate of the orbit ever
exceeds another. As a consequence, the halting problem is undecidable for loops that iterate a
polynomial map under a linear guard.

The proof rests on an elementary observation: on the \emph{lengths} of positive integers, that is
on their logarithms, multiplication acts as addition, and addition acts as maximum up to a
bounded error. A polynomial map with non-negative coefficients therefore acts on lengths as a
max-plus map, up to this error, and a max-plus map can run a counter machine. The error is kept
under control over infinitely many steps by measuring lengths in a unit that is itself a
coordinate of the map and is squared at every step. The proof is formalized in Lean~4.
\end{abstract}

\section{Introduction}\label{sec:intro}

A polynomial map $G\colon \Z^k \to \Z^k$ and an initial point $X(0) \in \Z^k$ define an orbit
$X(n+1) = G(X(n))$. Such orbits are the runs of polynomial loops, whose body is a single
polynomial assignment to all variables at once. The sequences of single coordinates are, up to
the choice of $\Z$ instead of $\Q$, the polynomial recursive sequences
of~\cite{CadilhacEtAl2020}. Three questions about an orbit are whether a given coordinate ever
becomes zero, whether it stays non-negative, and whether one given coordinate ever exceeds
another. For linear $G$ the first two are the \emph{Skolem problem} and the \emph{Positivity
problem} of linear recurrence sequences, and we keep these names for polynomial maps. We call the
third question \emph{Comparison}.

For linear $G$ the Skolem and the Positivity problem are famous problems that have been open for
decades. Positivity is
decidable for linear recurrences of order at most~$5$~\cite{OuaknineWorrell2014low} and for simple
ones of order at most~$9$~\cite{OuaknineWorrell2014simple}. In December 2026 it was announced that
the Skolem problem is decidable for all integer linear recurrences and Positivity for all simple
ones, first without a proof~\cite{Alpoge2026} and a few days later with a proof that was produced
by an AI system and is formalized in Lean~\cite{AstraBaccetti2026}. For polynomial maps we are not aware of an earlier proof that any of the three problems
is undecidable, nor of a decision procedure for them outside restricted classes of
maps~\cite{HarkFrohnGiesl2020} (see \cref{sec:related}). We show that Positivity and Comparison
are undecidable for polynomial maps.

A \emph{two-counter machine} is a finite program over two counters with values in $\N$, with
instructions for increment, decrement, zero test and halting. A \emph{configuration} is a
location of the program together with two counter values. It is undecidable whether a given
two-counter machine halts from a given configuration~\cite{Minsky1961,Minsky1967}, even for one
fixed machine when only the configuration varies.

\begin{theorem}[Main theorem]\label{thm:main}
From a two-counter machine $M$ and a configuration $c$ of $M$ one can compute a polynomial map
$G\colon \Z^k \to \Z^k$, an initial point $X(0) \in \Z_{>0}^k$ and two coordinates $i \neq j$
such that, for the orbit $X(n) = G^n(X(0))$,
\[
  M \text{ halts from } c
  \quad\Longleftrightarrow\quad
  X_i(n) > X_j(n) \text{ for some } n \geq 0 .
\]
The map $G$ has degree $12$ and coefficients in $\{0,1,2\}$. It depends only on $M$ and not on
$c$, and so do $k$, $i$ and $j$.
\formal{Machine.halts\_iff}
\end{theorem}

\begin{corollary}\label{cor:undecidable}
For polynomial maps $G\colon \Z^k \to \Z^k$ the following problems are undecidable, each even
for one fixed map $G$ and fixed coordinates, with only the initial point $X \in \Z^k$ as input:
\begin{enumerate}
\item\label{cor:compare} \textup{(Comparison.)} Is $G^n(X)_i > G^n(X)_j$ for some $n$?
\item\label{cor:positivity} \textup{(Positivity.)} Is $G^n(X)_i \geq 0$ for all $n$?
\item\label{cor:loop} \textup{(Halting.)} Does the loop
  \textup{\texttt{while ($X_j > X_i$) $X$ := $G(X)$}} halt on $X$?
\end{enumerate}
\formal{exists\_polynomial\_map\_positivity\_undecidable}
\end{corollary}

Positivity follows from Comparison by adding the difference of the two coordinates as a new
coordinate. The maps of the corollary have degree $12$. \Cref{sec:main} also treats strict and
ultimate positivity, and it shows that Comparison and Positivity remain undecidable for
homogeneous maps and for maps of degree~$2$.

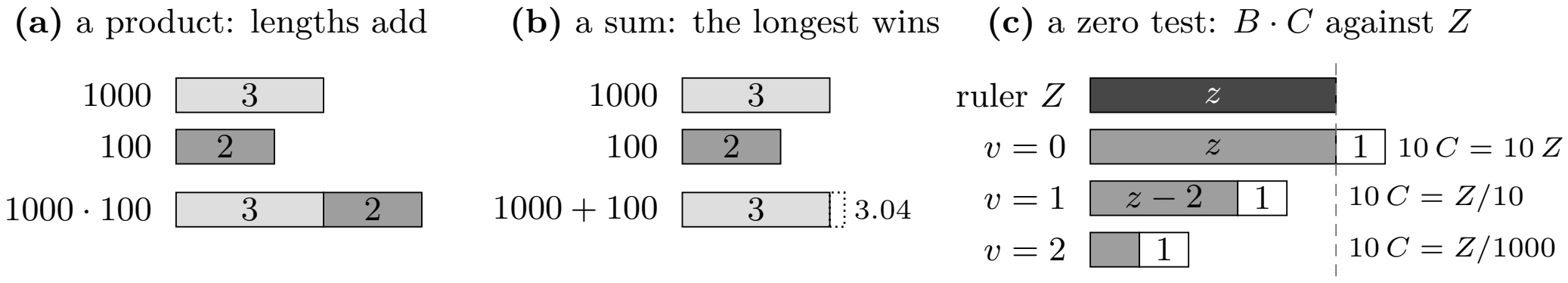
\begin{figure}[!ht]
\centering
\begin{tikzpicture}[x=0.43cm, y=1cm, font=\footnotesize, line width=0.35pt,
  loc/.style={fill=black!13, draw=black},
  rul/.style={fill=black!72, draw=black, text=white},
  cnt/.style={fill=black!38, draw=black},
  uni/.style={fill=white, draw=black},
  note/.style={font=\scriptsize, inner sep=1pt}]
  \newcommand{\seg}[5]{\draw[#4] (#1,#3-0.15) rectangle node[inner sep=0pt]{#5} (#1+#2,#3+0.15);}
  \node[anchor=west] at (-3.6,0.62) {\textbf{(a)} a product: lengths add};
  \node[left] at (-0.2,0) {$1000$};             \seg{0}{3}{0}{loc}{$3$}
  \node[left] at (-0.2,-0.45) {$100$};           \seg{0}{2}{-0.45}{cnt}{$2$}
  \node[left] at (-0.2,-1.0) {$1000 \cdot 100$}; \seg{0}{3}{-1.0}{loc}{$3$} \seg{3}{2}{-1.0}{cnt}{$2$}
  \begin{scope}[shift={(10.3,0)}]
    \node[anchor=west] at (-3.8,0.62) {\textbf{(b)} a sum: the longest wins};
    \node[left] at (-0.2,0) {$1000$};           \seg{0}{3}{0}{loc}{$3$}
    \node[left] at (-0.2,-0.45) {$100$};         \seg{0}{2}{-0.45}{cnt}{$2$}
    \node[left] at (-0.2,-1.0) {$1000 + 100$};   \seg{0}{3}{-1.0}{loc}{$3$}
    \draw[densely dotted, line width=0.5pt] (3,-1.15) rectangle (3.3,-0.85);
    \node[right, note] at (3.4,-1.0) {$3.04$};
  \end{scope}
  \begin{scope}[shift={(18.6,0)}]
    \node[anchor=west] at (-2.4,0.62) {\textbf{(c)} a zero test: $B \cdot C$ against $Z$};
    \node[left] at (-0.2,0) {ruler $Z$};    \seg{0}{5}{0}{rul}{$z$}
    \node[left] at (-0.2,-0.45) {$v = 0$};  \seg{0}{5}{-0.45}{cnt}{$z$}      \seg{5}{1}{-0.45}{uni}{$1$}
    \node[left] at (-0.2,-0.9) {$v = 1$};   \seg{0}{3}{-0.9}{cnt}{$z - 2$}   \seg{3}{1}{-0.9}{uni}{$1$}
    \node[left] at (-0.2,-1.35) {$v = 2$};  \seg{0}{1}{-1.35}{cnt}{}         \seg{1}{1}{-1.35}{uni}{$1$}
    \draw[black!55, densely dashed] (5,0.28) -- (5,-1.6);
    \node[right, note] at (6.15,-0.45) {$10\,C = 10\,Z$};
    \node[right, note] at (5.15,-0.9) {$10\,C = Z/10$};
    \node[right, note] at (5.15,-1.35) {$10\,C = Z/1000$};
  \end{scope}
\end{tikzpicture}
\caption{The idea, with lengths drawn as bars (base $B = 10$). (a) The length of a product is the
sum of the lengths. (b) The length of a sum of two numbers is that of the longer one, up to a sliver of at most
$\log_B 2 \approx 0.30$ (dotted); here the sliver is $0.04$. (c) A zero test. A counter value $v$ is stored as a number $C = Z/B^{2v}$, which is $2v$ shorter
than the \emph{ruler} $Z$. Then $B \cdot C$ is $B$ times the ruler if $v = 0$, and at
most a $B$-th of the ruler otherwise.}
\label{fig:idea}
\end{figure}

\subparagraph*{How a polynomial branches.}
A machine has to branch, and the dynamical systems that are known to simulate machines have a
way to branch built into them: the map is
piecewise affine~\cite{Moore1990,KoiranCosnardGarzon1994}, or trigonometric~\cite{KoiranMoore1999},
or it uses a rectifying function~\cite{SiegelmannSontag1995,Hyotyniemi1996}, or there are several
maps to choose from. A single polynomial map has none of these. It applies the same arithmetic at
every step. Nevertheless it does branch, namely on the \emph{lengths} of its coordinates. The
length of a positive integer is its logarithm, which up to rounding is its number of digits.

The length of a product is the sum of the lengths (\cref{fig:idea}a). The length of a sum of two
positive integers is the maximum of the lengths, up to one digit (\cref{fig:idea}b). On lengths, a
polynomial with non-negative coefficients therefore computes a maximum of sums: its longest
monomial wins. A maximum is a branch. In
\[
  X' \;=\; T_0 \cdot P \;+\; T_+ \cdot Q
\]
the new value $X'$ is as long as the longer of the two products, up to one digit. If the
\emph{flag} $T_0$ is longer than the flag $T_+$ by a clear margin, then $X'$ is as long as
$T_0 P$ and $Q$ has no influence. If $T_+$ is the longer flag, $P$ has none. So the flags select
which of $P$ and $Q$ is carried on.

A zero test sets such flags. Store the value $v$ of a counter as a number $C$ that is $2v$ digits
shorter than a reference number $Z$, the \emph{ruler}. In base $B$ this means $C = Z / B^{2v}$.
Now let
\[
  T_0' \;=\; B \cdot C, \qquad T_+' \;=\; Z .
\]
If $v = 0$, the flag $T_0'$ is $B$ times the flag $T_+'$. If $v \geq 1$, it is at most a $B$-th
of it (\cref{fig:idea}c). The factor $2$ in $2v$ gives this margin on both sides, since with
$C = Z / B^{v}$ the two flags would be equal at $v = 1$. \Cref{sec:machine} builds the map of a
counter machine along these lines, with one flag for every location of the machine. It builds it
first as a map on lengths that uses only maxima and sums. Replacing $\max$ by $+$ and $+$ by $\cdot$ then
gives a polynomial map whose lengths follow the max-plus map up to one digit per step.

\subparagraph*{Keeping the error small.}
The difficulty lies in the words ``up to one digit''. The machine may run forever, and an error
of one digit per step adds up without bound. Polynomial \emph{differential} equations do simulate
machines~\cite{GracaCampagnoloBuescu2008}, but in continuous time a variable can travel
arbitrarily close to a target and wait, whereas in discrete time a small error made in one step
is still there in the next one. We deal with the error by two ideas.
\begin{itemize}
\item \emph{A unit that grows.} A sum of two numbers is at most $2$ times the larger one, so it
  is longer by at most the length of the number $2$. We measure lengths in a unit that is itself
  a coordinate of the map and is squared at every step, and we square all other coordinates along
  with it. Measured in the current unit, squaring leaves every length unchanged, but the length
  of the fixed number $2$ halves at every step. So the error of step $n$ is $2^{-n}$ times the
  error of step $0$. The errors form a geometric series, and their sum is twice the error of
  step $0$, which is small if the base $B$ is large (\cref{lem:lengths,prop:lift}).
\item \emph{A map that does not amplify.} A small total error is still not enough, because the map
  $x \mapsto \max(2x, 0)$ doubles an error at every step (\cref{ex:stretch}). The max-plus map of
  a machine does not have this problem. A counter enters each term of this map at most once, so the
  errors of the counters only add up. What is doubled is the margin by which the longest flag
  leads, and a margin only has to be large (\cref{prop:invariant}).
\end{itemize}

\subparagraph*{Formalization.}
The results of this paper are formalized in Lean~4 with
Mathlib~\cite{deMouraUllrich2021,Mathlib2020}, without \lean{sorry} and without axioms beyond
the three standard ones of
Lean.\footnote{\url{https://github.com/mmsbrggr/polynomial-positivity}}
A formalized statement ends with the name of its formal counterpart. The undecidability of the
halting problem for two-counter machines is taken from an existing Lean
development.\footnote{\url{https://github.com/jiamo/lambda-computability}}

\section{Polynomial maps act on lengths}\label{sec:lengths}

We measure the length of an integer in a \emph{unit}, which is an integer $U \geq 2$. The
\emph{length} of a positive integer $A$ in the unit $U$ is $\log_U A$. Up to rounding, this is
the number of digits of $A$ in base $U$. The unit itself has length $1$, and $U^d$ has
length $d$. In every unit, lengths obey two rules, the second because a sum of $m$ positive
integers lies between the largest of them and $m$ times the largest. For positive integers
$A_1, \dots, A_m$,
\begin{gather*}
  \log_U (A_1 \cdots A_m) \;=\; \log_U A_1 + \dots + \log_U A_m , \tag{product rule} \\
  \max_i\, \log_U A_i \;\leq\; \log_U (A_1 + \dots + A_m) \;\leq\; \max_i\, \log_U A_i + \log_U m .
    \tag{sum rule}
\end{gather*}

Fix an integer $B \geq 2$, the \emph{base}, and take it as the unit. The two rules tell us how
to turn a maximum of $m$ \emph{terms}, each a sum of variables and of constants from $\N$, into
a polynomial with non-negative coefficients. In every term, a $+$ becomes a product and a
constant $d$ becomes $B^d$, the number of length $d$. This turns the term into a monomial, and
the $\max$ becomes the sum of these monomials. For example, $\max(x + y,\, 2y + 1)$ becomes
$XY + BY^2$. If $X$ and $Y$ have the lengths $x$ and $y$, then by the product rule the monomials
$XY$ and $BY^2$ have the lengths $x + y$ and $2y + 1$, and by the sum rule the polynomial has
the length $\max(x + y,\, 2y + 1)$ up to an error of at most $\log_B 2$. Only the rule for
$\max$ is inexact, because of the error of at most $\log_B m$ in the sum rule.

\begin{figure}[t]
\centering
\begin{tikzpicture}
\begin{axis}[
  width=0.56\linewidth, height=4.9cm,
  xlabel={step $n$}, ylabel={length of $X(n)$},
  xmin=0, xmax=6, ymin=0, ymax=2.2, xtick={0,...,6}, ytick={0,0.5,1,1.5,2},
  legend pos=outer north east, legend cell align=left,
  legend style={draw=none, font=\footnotesize},
  label style={font=\small}, tick label style={font=\footnotesize},
  clip=true]
  \addplot[black, thick, dashed, mark=square*, mark options={solid, scale=0.8}]
    table[x=n, y=fixed] {generated/errors.dat};
  \addlegendentry{$X' = X + Y$, fixed unit}
  \addplot[black, thick, mark=*, mark options={scale=0.8}]
    table[x=n, y=squared] {generated/errors.dat};
  \addlegendentry{$X' = (X + Y)^2$, unit squared}
  \addplot[black, thick, dotted, mark=triangle*, mark options={solid, scale=1.0}]
    table[x=n, y=stretch] {generated/errors.dat};
  \addlegendentry{$X' = (X^2 + 1)^2$, unit squared}
  \addplot[black!50, thin, domain=0:6] {1};
  \addlegendentry{length of the unit}
\end{axis}
\end{tikzpicture}
\caption{Three integer orbits whose max-plus orbit is constantly $0$, for $B = 10$. Lengths are
measured in the current unit, so the plotted length is the accumulated error. With a fixed unit
it grows linearly. With a squared unit it stays below $2\log_B 2 \approx 0.6$. In the third orbit
the map itself doubles the first error at every step (\cref{ex:stretch}).}
\label{fig:errors}
\end{figure}
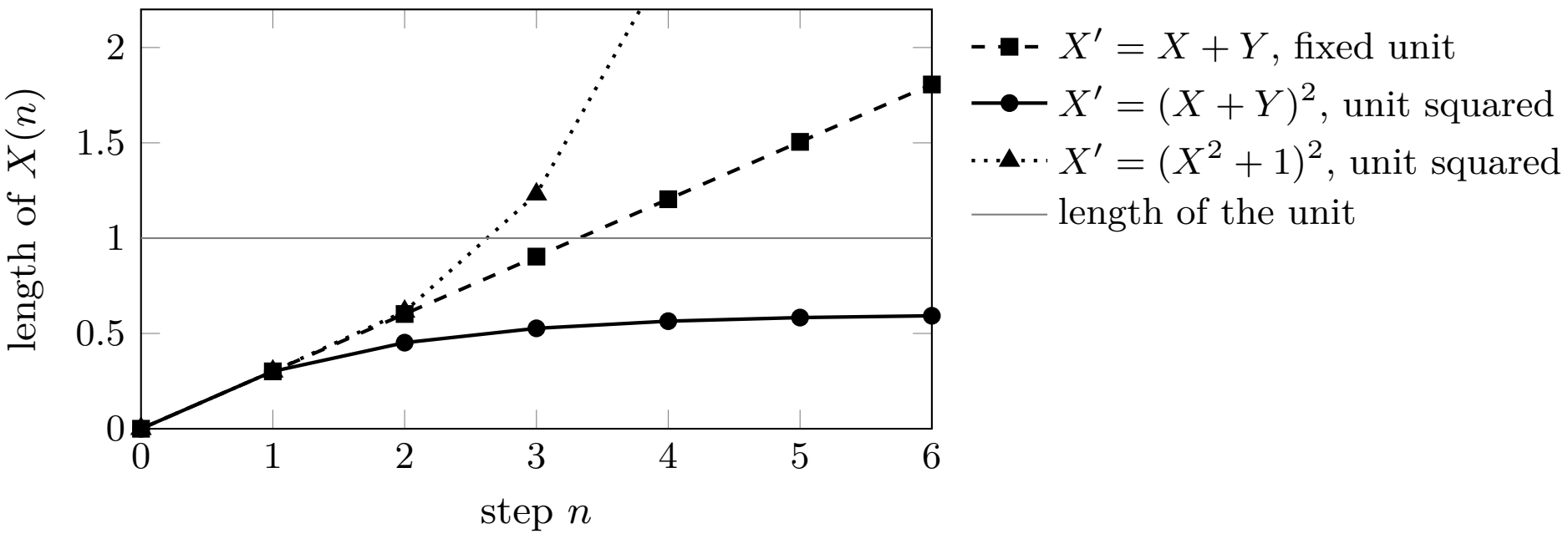

When a map is iterated, this error is made at every step, and the errors can add up. For
example, let $x' = y' = \max(x, y)$, where a prime denotes the new value of a coordinate. It
becomes the map $X' = Y' = X + Y$. The orbit of the first map from $(0, 0)$ stays at $(0, 0)$.
The orbit of the second from $X = Y = 1$, of length $0$, is $X(n) = Y(n) = 2^n$, and its
length $n \log_B 2$ grows without bound (\cref{fig:errors}).

The remedy is to let the unit grow. The error $\log_U m$ of the sum rule is the length of a
fixed number, and a fixed number is shorter in a larger unit. In the squared unit it is half as
long: $\log_{U^2} m = \tfrac{1}{2} \log_U m$. A larger unit shortens every other number as well,
unless the number is squared along with the unit: $\log_{U^2} (A^2) = \log_U A$. We therefore
square the unit at every step, and with it the new value of every coordinate. The unit starts
at the base $B$, so the unit of step $n$ is $B^{2^n}$, and we write
\[
  \len_n(A) \;=\; \log_{B^{2^n}} A \;=\; \frac{\log_B A}{2^n}
\]
for the length of a positive integer $A$ \emph{at step $n$}. A coordinate may also be $0$. We
set $\len_n(0) = -\infty$, which is smaller than every real number, and $-\infty + x = -\infty$
for all $x$.

\begin{lemma}[Lengths lemma]\label{lem:lengths}
For all non-negative integers $A_1, \dots, A_m$ with $m \geq 1$ and all $n \geq 0$,
\[
  \max_i\, \len_n(A_i) \;\leq\; \len_{n+1}\bigl( (A_1 + \dots + A_m)^2 \bigr) \;\leq\;
  \max_i\, \len_n(A_i) + \frac{\log_B m}{2^n} .
\]
\formal{MaxPlus.length\_sum\_bounds, length\_sq}
\end{lemma}

\begin{proof}
Squaring doubles the logarithm and the new unit doubles the denominator, so the middle is
$\len_n(A_1 + \dots + A_m)$. If all $A_i$ are $0$, all three sides are $-\infty$. Otherwise the sum lies between its largest term $A$ and $mA$, and $\len_n(mA) = \len_n(A) + \log_B(m)/2^n$.
\end{proof}

For the example above, the squared map is $X' = Y' = (X + Y)^2$. By \cref{lem:lengths} the
length $\len_n(X(n))$ grows by at most $(\log_B 2)/2^n$ from step $n$ to step $n + 1$. From
$X = Y = 1$ it therefore stays below $2 \log_B 2$ at all steps (\cref{fig:errors}).

By \cref{lem:lengths} we can translate a whole map whose coordinates are maxima of terms, and
the lengths of the resulting polynomial map follow it at every step, up to the error of the
lemma. One point needs care. A constant $d$ must become the number of length $d$ in the current
unit. At step $n$ this is $(B^{2^n})^d$, which is not a fixed coefficient. The unit therefore
has to be a coordinate of the polynomial map itself.

\begin{definition}[Max-plus map and its lift]\label{def:lift}
Let $\Rmax = \R \cup \{-\infty\}$. A \emph{term} in the coordinates $x_1, \dots, x_k$ is a sum
$d + a_1 x_1 + \dots + a_k x_k$ with $d, a_1, \dots, a_k \in \N$, in which a coordinate with
$a_j = 0$ does not occur. A \emph{max-plus map} $F\colon \Rmax^k \to \Rmax^k$ is given by a
finite set of terms for every coordinate $i$, and $F_i(x)$ is the maximum of the values of these
terms at $x$.

The \emph{monomial} of the term $d + a_1 x_1 + \dots + a_k x_k$ is
$b^{d} X_1^{a_1} \cdots X_k^{a_k}$. The \emph{lift} of $F$ is the polynomial map
$G = \bigl( L_1^2, \dots, L_k^2,\, b^2 \bigr)$ in the coordinates $X_1, \dots, X_k$ and $b$,
where $L_i$ is the sum of the monomials of the terms of coordinate $i$:
\[
  F_i(x) = \max_{\textup{terms}} \bigl( d + a_1 x_1 + \dots + a_k x_k \bigr),
  \qquad
  L_i(X, b) = \sum_{\textup{terms}} b^{d} X_1^{a_1} \cdots X_k^{a_k} .
\]
The coordinate $b$ is called the \emph{unit}. A coordinate without terms is $-\infty$ in $F$ and
$0$ in $G$.
\formal{MaxPlus.Map.lift}
\end{definition}

Throughout, a capital letter denotes a coordinate of the lift, which is an integer, and the same
letter in lower case denotes the corresponding coordinate of $F$, which describes its length.
The unit $b$ is the only coordinate of the lift that we write in lower case. When it starts at
$B$, its length is $1$ at every step, so $F$ needs no coordinate for it. For example, a
coordinate $\max(x + y,\, 2y + 1)$ of $F$ becomes $(XY + bY^2)^2$ in $G$.

Along an orbit of the lift with $b(0) = B$, let $x_i(n) = \len_n(X_i(n))$ be the length of the
coordinate $X_i$ at step $n$. By \cref{lem:lengths} the point $x(n+1)$ is $F(x(n))$ only up to
an error, so the lengths need not form an orbit of $F$. They form what we call a pseudo-orbit.

\begin{definition}[Pseudo-orbit]\label{def:pseudo}
Let $F\colon \Rmax^k \to \Rmax^k$ be a max-plus map and let
$\varepsilon_0, \varepsilon_1, \dots$ be non-negative real numbers. A sequence
$x(0), x(1), \dots$ of points of $\Rmax^k$ is a \emph{pseudo-orbit} of $F$ with \emph{errors}
$(\varepsilon_n)$ if, for all $n \geq 0$ and all coordinates $i$,
\[
  F_i(x(n)) \;\leq\; x_i(n+1) \;\leq\; F_i(x(n)) + \varepsilon_n .
\]
Its \emph{total error} is $\sum_n \varepsilon_n$.
\formal{MaxPlus.PseudoOrbit}
\end{definition}

\begin{proposition}[The lengths of the lift]\label{prop:lift}
Let $F$ be a max-plus map in which every coordinate has at most $m$ terms, for some $m \geq 1$,
and let $(X(n), b(n))$ be the orbit of its lift from a point with $X(0) \in \N^k$ and
$b(0) = B$. Then the lengths $x_i(n) = \len_n(X_i(n))$ form a pseudo-orbit of $F$ with errors
$\varepsilon_n = (\log_B m)/2^n$. Its total error is $2 \log_B m$, which is at most a given
$E > 0$ as soon as $B \geq m^{2/E}$.
\formal{MaxPlus.lengths\_lemma, sum\_stepErr\_lt}
\end{proposition}

\begin{proof}
The unit is squared at every step, so $b(n) = B^{2^n}$ is the unit of step $n$, and
$\len_n(b(n)) = 1$. By the product rule, the length at step $n$ of the monomial of a term is
therefore the value of the term at $x(n)$. (If a factor of the monomial is $0$, both are
$-\infty$.) The coordinate $X_i(n+1)$ is the square of the sum of at most $m$ such monomials.
\Cref{lem:lengths}, applied to these monomials and to zeros in place of the missing ones, gives
$F_i(x(n)) \leq x_i(n+1) \leq F_i(x(n)) + (\log_B m)/2^n$. The total error is $2 \log_B m$
because $\sum_n 2^{-n} = 2$, and $2 \log_B m \leq E$ means $B \geq m^{2/E}$.
\end{proof}

A small total error does not mean that a pseudo-orbit stays close to the orbit of $F$: the
error of one step enters $F$ again at the next step, and $F$ may amplify it. To learn something about the
integers from the max-plus map, we therefore need a property that holds for \emph{all}
pseudo-orbits of $F$ with small total error, not just for its orbit. Even boundedness of the
orbit is not such a property.

\begin{example}[Stretching]\label{ex:stretch}
Let $F(x) = \max(2x, 0)$. Its orbit from $0$ is constantly $0$. Its lift is
$X' = (X^2 + 1)^2$ with $b' = b^2$. From $X(0) = 1$, of length $0$, we get $X(1) = 4$, of length
$x(1) = \log_B 2$. Here the two monomials $X^2$ and $1$ are equal, so the new length exceeds
$F(x(0)) = 0$ by the full error $\varepsilon_0$. From then on $X^2 + 1 \geq X^2$ gives
$x(n+1) \geq 2x(n)$, so $x(n) \geq 2^{n-1} \log_B 2$ for all $n \geq 1$. For every base $B$ the
lengths are unbounded, and $X(n)$ becomes longer than the unit, although the max-plus orbit
says that it has length $0$ forever.
\formal{MaxPlus.stretch\_length\_gt\_one}
\end{example}

\Cref{sec:machine} builds a max-plus map for a counter machine in which the current location of
the machine can be read off every pseudo-orbit with small total error
(\cref{prop:invariant}).

\section{A counter machine in max-plus arithmetic}\label{sec:machine}

\subsection{Machines}\label{sec:programs}

We use two-counter machines in the following form. A machine $M$ has a finite set $\Lambda$ of
locations with one instruction each. We write $v_1, v_2 \in \N$ for the values of its counters and $(q; v_1, v_2)$ for a
configuration. One location $h$ is the \emph{halting location}, and a \emph{run} is the infinite
sequence of configurations that follows a given one.
\begin{center}
\begin{tabular}{@{}ll@{\qquad\qquad}ll@{}}
$\add(r, p)$ & increment $v_r$, go to $p$ & $\nop(p)$ & go to $p$ \\
$\sub(r, p)$ & decrement $v_r$, go to $p$ & $\test(r, q_0, q_+)$ & go to $q_0$ if $v_r = 0$,
  to $q_+$ otherwise
\end{tabular}
\end{center}
A \emph{test target} is a location that is one of the two targets $q_0, q_+$ of some $\test$. We
assume that (i) the targets of every $\test$ are distinct and have $\nop$ instructions, (ii) the halting location $h$ has the instruction $\nop(h)$ and is not a test target, and (iii) on the runs we
consider, a $\sub(r, \cdot)$ is executed only when $v_r \geq 1$. The assumptions on test targets are explained in Step~4 of \cref{sec:map}. Every two-counter machine is
brought into this form by splitting each decrement with zero test at $q$ into
$q\colon \test(r, q_0, q_+)$, $q_0\colon \nop(\cdot)$, $q_+\colon \nop(q_-)$,
$q_-\colon \sub(r, \cdot)$. Halting becomes reaching $h$.
\formal{Machine.compile}

\subparagraph*{Running example.}
The machine that moves counter $1$ to counter $2$ has the \exLocsWord{} locations
\[
  u\colon \test(1, u_0, u_+), \quad
  u_0\colon \nop(h), \quad
  u_+\colon \nop(u_-), \quad
  u_-\colon \sub(1, s), \quad
  s\colon \add(2, u), \quad
  h\colon \nop(h).
\]
From the configuration $(u; 1, 0)$ it visits $u, u_+, u_-, s, u, u_0, h, h, \dots$

\subsection{The map, in four steps}\label{sec:map}

We now build the max-plus map $F$ of a machine $M$. Its coordinates are $z$, $c_1$, $c_2$ and
$t_q$ for $q \in \Lambda$, and the coordinates $T_q$ of its lift are the flags of the
introduction. In this subsection we follow the orbit of $F$ itself, without errors. Errors
return in \cref{sec:invariant}.

A max-plus map can add a constant to a coordinate but cannot subtract one, so a counter that is
stored as a coordinate could not be decremented. We therefore store everything in
\emph{differences} to the coordinate $z$, the \emph{ruler}.

\begin{definition}[Positions and lead]\label{def:positions}
For a point with the coordinates $z$, $c_1$, $c_2$ and $t_q$ let
\[
  \kappa_r \;=\; z - c_r \quad (r \in \{1, 2\})
  \qquad\text{and}\qquad
  \sigma_q \;=\; t_q - z \quad (q \in \Lambda) .
\]
We call $\sigma_q$ the \emph{position} of the location $q$, and $q$ is \emph{above} the ruler if
its position is positive. A location \emph{leads by $g$} if the positions of all other locations
are smaller than its own by $g$ or more. Its \emph{lead} is the largest such $g$.
\end{definition}

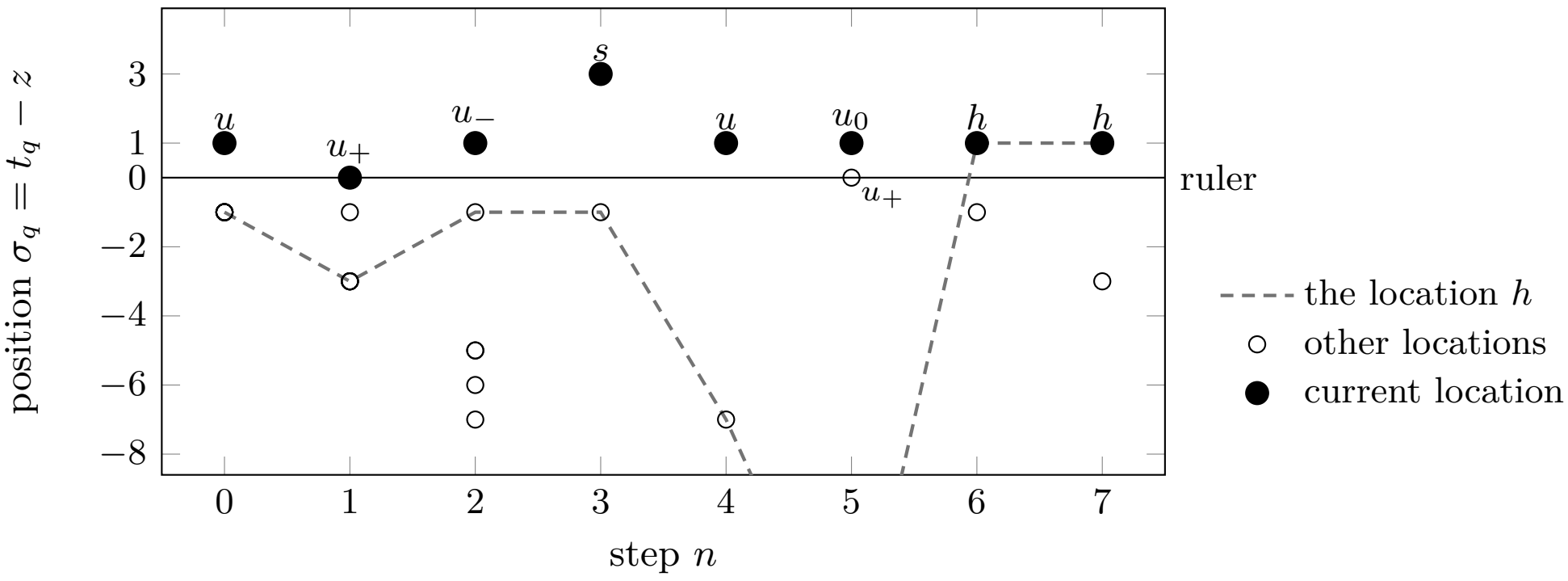
\begin{figure}[t]
\centering
\begin{tikzpicture}
\begin{axis}[
  width=0.7\linewidth, height=5.4cm,
  xlabel={step $n$}, ylabel={position $\sigma_q = t_q - z$},
  xmin=-0.5, xmax=7.5, ymin=-8.6, ymax=4.9,
  xtick={0,...,7}, ytick={-8,-6,-4,-2,0,1,3},
  extra y ticks={0}, extra y tick labels={ruler},
  extra y tick style={ytick pos=right, yticklabel pos=right},
  label style={font=\small}, tick label style={font=\footnotesize},
  legend style={at={(1.04,0.28)}, anchor=west, draw=none, font=\footnotesize},
  legend cell align=left,
  clip=true]
  \addplot[black, thin, forget plot] coordinates {(-0.5,0) (7.5,0)};
  \addplot[black!55, densely dashed, thick] table[x=n, y=sigma] {generated/pos_h.dat};
  \addlegendentry{the location $h$}
  \addplot[only marks, mark=o, mark size=1.9pt, black] table[x=n, y=sigma] {generated/pos_other.dat};
  \addlegendentry{other locations}
  \addplot[only marks, mark=*, mark size=2.6pt, black,
    nodes near coords={$\pgfplotspointmeta$}, point meta=explicit symbolic,
    every node near coord/.style={above, font=\footnotesize, inner sep=3pt}]
    table[x=n, y=sigma, meta=name] {generated/pos_cur.dat};
  \addlegendentry{current location}
  \node[font=\scriptsize, anchor=north west, inner sep=2pt] at (axis cs:5,0) {$u_+$};
\end{axis}
\end{tikzpicture}
\caption{The orbit of the max-plus map of the running example from $(u; 1, 0)$, in positions
relative to the ruler. The location with the largest position is the current location of the
machine at every step. It is above the ruler and all others are below, except that the test
target $u_+$ is \emph{on} the ruler after each test, namely at step $1$, where it is current, and at
step $5$, where it is not. The lead is $1$ after a test and at least $2$ otherwise. The location $h$ is above the
ruler exactly from step $6$ on. Positions below $-8$ are cut off.}
\label{fig:positions}
\end{figure}

The difference $\kappa_r$ stores counter $r$, as $\kappa_r = 2v_r$. The current location of the
machine is stored as the location with the largest position, and its lead is the margin of the
introduction. We want the orbit of $F$ to satisfy, at every step,
\begin{equation}\label{eq:goal}
    \kappa_r = 2v_r, \qquad
  \text{the current location is at $1$ or above}, \qquad
  \text{all others are at $-1$ or below},
\end{equation}
with one exception that Step~4 explains: directly after a test, its target $q_+$ is at position $0$, whether it is
the current location or not. \Cref{fig:positions} shows such an orbit. We build
$F$ in four steps, and \cref{def:machine} collects the result.

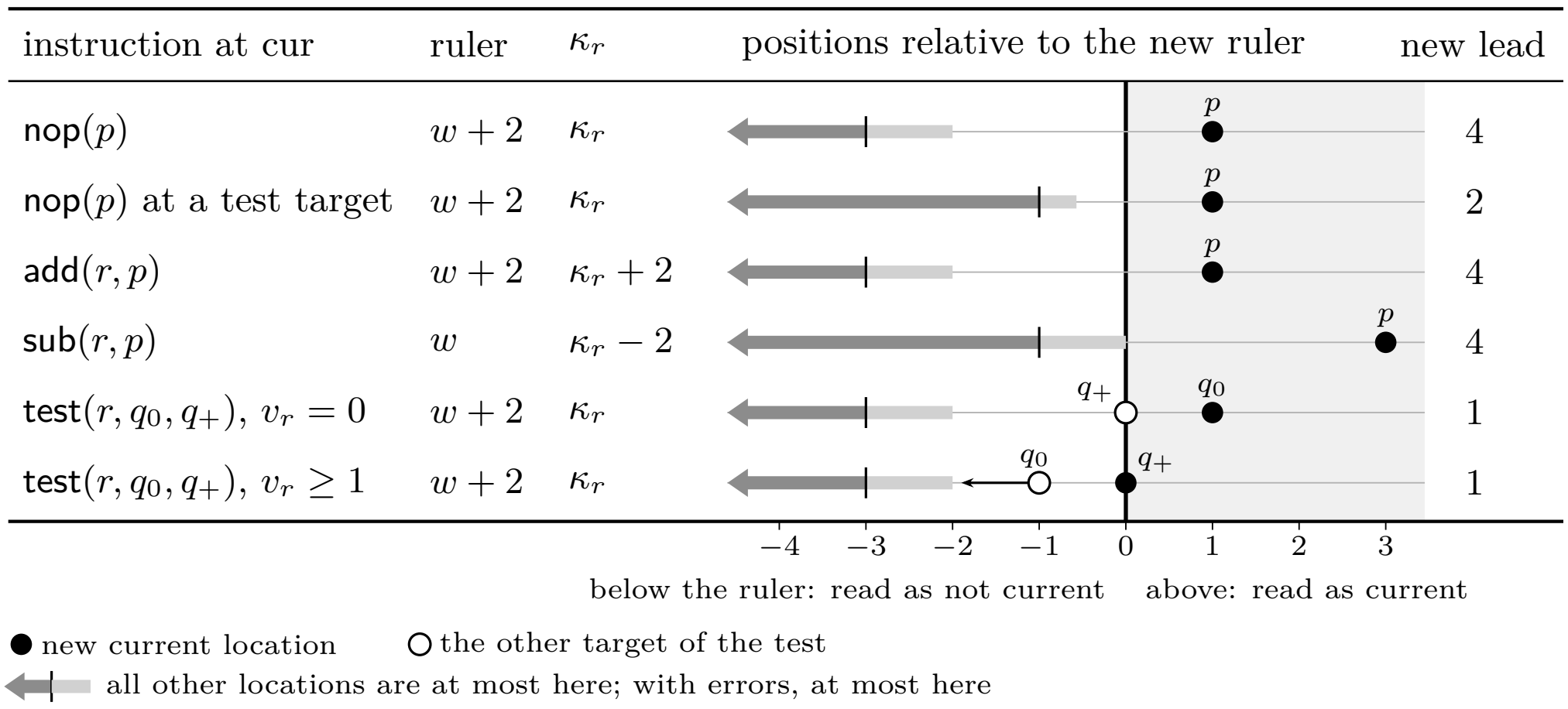
\begin{figure}[t]
\centering
\begin{tikzpicture}[x=0.74cm, y=0.6cm, font=\small, line width=0.35pt,
  cur/.style={circle, fill=black, inner sep=0pt, minimum size=5.2pt},
  tgt/.style={circle, draw=black, fill=white, inner sep=0pt, minimum size=5.2pt, line width=0.6pt},
  oth/.style={line width=3.2pt, black!45, -{Triangle[length=5pt, width=6.5pt]}},
  err/.style={line width=3.2pt, black!18},
  lab/.style={font=\scriptsize, inner sep=1.5pt}]
  \def\xa{-12.9} \def\xb{-8.2} \def\xc{-6.6} \def\xl{-4.6} \def\xr{3.45} \def\xg{3.75} \def\xe{5.05}
  \def\ybot{-5.55}
  \fill[black!6] (0,0.72) rectangle (\xr,\ybot);
  \draw[line width=0.8pt] (\xa,1.75) -- (\xe,1.75);
  \node[anchor=west] at (\xa,1.25) {instruction at $\cu$};
  \node[anchor=west] at (\xb,1.25) {ruler};
  \node[anchor=west] at (\xc,1.25) {$\kappa_r$};
  \node[anchor=west] at (\xl,1.25) {positions relative to the new ruler};
  \node[anchor=west] at (\xg-0.75,1.25) {new lead};
  \draw[line width=0.5pt] (\xa,0.72) -- (\xe,0.72);
  \draw[line width=1pt] (0,0.72) -- (0,\ybot);
  \newcommand{\row}[5]{%
    \node[anchor=west] at (\xa,#1) {#2}; \node[anchor=west] at (\xb,#1) {#3};
    \node[anchor=west] at (\xc,#1) {#4}; \node[anchor=west] at (\xg,#1) {#5};
    \draw[black!30] (\xl,#1) -- (\xr,#1);}
  \newcommand{\others}[3]{\draw[err] (#2,#1) -- (#2+#3,#1); \draw[oth] (#2,#1) -- (\xl,#1);
    \draw[black, line width=0.6pt] (#2,#1-0.22) -- (#2,#1+0.22);}
  \row{0}{$\nop(p)$}{$w+2$}{$\kappa_r$}{$4$}
    \others{0}{-3}{1} \node[cur] at (1,0) {}; \node[lab, above] at (1,0.12) {$p$};
  \row{-1}{$\nop(p)$ at a test target}{$w+2$}{$\kappa_r$}{$2$}
    \others{-1}{-1}{0.43} \node[cur] at (1,-1) {}; \node[lab, above] at (1,-0.88) {$p$};
  \row{-2}{$\add(r,p)$}{$w+2$}{$\kappa_r+2$}{$4$}
    \others{-2}{-3}{1} \node[cur] at (1,-2) {}; \node[lab, above] at (1,-1.88) {$p$};
  \row{-3}{$\sub(r,p)$}{$w$}{$\kappa_r-2$}{$4$}
    \others{-3}{-1}{1} \node[cur] at (3,-3) {}; \node[lab, above] at (3,-2.88) {$p$};
  \row{-4}{$\test(r,q_0,q_+)$, $v_r=0$}{$w+2$}{$\kappa_r$}{$1$}
    \others{-4}{-3}{1} \node[cur] at (1,-4) {}; \node[lab, above] at (1,-3.88) {$q_0$};
    \node[tgt] at (0,-4) {}; \node[lab, above left] at (-0.05,-3.95) {$q_+$};
  \row{-5}{$\test(r,q_0,q_+)$, $v_r\geq 1$}{$w+2$}{$\kappa_r$}{$1$}
    \others{-5}{-3}{1}
    \draw[line width=0.6pt, -{Stealth[length=3pt]}] (-1,-5) -- (-1.9,-5);
    \node[tgt] at (-1,-5) {}; \node[lab, above] at (-1.05,-4.88) {$q_0$};
    \node[cur] at (0,-5) {}; \node[lab, above right] at (0.05,-4.95) {$q_+$};
  \draw[line width=0.8pt] (\xa,\ybot) -- (\xe,\ybot);
  \foreach \x in {-4,-3,-2,-1,1,2,3} {\draw (\x,\ybot) -- (\x,\ybot-0.12); \node[lab, below] at (\x,\ybot-0.12) {$\x$};}
  \draw (0,\ybot) -- (0,\ybot-0.12); \node[lab, below] at (0,\ybot-0.12) {$0$};
  \node[lab, anchor=east] at (-0.15,\ybot-0.95) {below the ruler: read as not current};
  \node[lab, anchor=west] at (0.15,\ybot-0.95) {above: read as current};
  \def\yl{-7.3}
  \node[cur] at (\xa+0.15,\yl) {}; \node[lab, anchor=west] at (\xa+0.3,\yl) {new current location};
  \node[tgt] at (\xa+4.75,\yl) {}; \node[lab, anchor=west] at (\xa+4.9,\yl) {the other target of the test};
  \draw[oth] (\xa+0.5,\yl-0.6) -- (\xa-0.05,\yl-0.6); \draw[black, line width=0.6pt] (\xa+0.5,\yl-0.82) -- (\xa+0.5,\yl-0.38);
  \draw[err] (\xa+0.5,\yl-0.6) -- (\xa+0.95,\yl-0.6);
  \node[lab, anchor=west] at (\xa+1.05,\yl-0.6) {all other locations are at most here; with errors, at most here};
\end{tikzpicture}
\caption{One exact step of $F$ for every instruction, with the new ruler and the new $\kappa_r$
in terms of $w = z + 2t_{\cu}$. The marks show where the locations land when the lead before the
step is the smallest that occurs, which is $2$, or $1$ at a test target. A larger lead moves the grey
arrows further left, and a larger $v_r$ moves $q_0$ further left. The last column is the
smallest new lead. Light grey bounds how far the end of an arrow moves in a pseudo-orbit with total error $E$, namely by
$7E$, and for a $\nop$ at a test target by $3E$ (drawn for $E = 1/7$). The dots move by at most $E$. The $\sub$ row is the one
that limits $E$, at $-1 + 7E$.}
\label{fig:step}
\end{figure}

\subparagraph*{Step 1: every location contributes.}
A max-plus map cannot ask which location is current, because it can only take maxima. So
\emph{every} location $q$ contributes terms $y + d + 2t_q$ to the new coordinates, where $y$ is
$z$ or a $c_r$ and $d \leq 3$ is a constant. The part $y + d$ is what the instruction at $q$
would do. We say that a term \emph{wins} a maximum if it is larger than every other term of
that maximum. Let $\cu$ be the current location. If it leads by $g$, the part $2t_{\cu}$ puts
its terms ahead of the terms of every other location by $2g$, so they win every maximum in which
the parts $y + d$ differ by less than $2g$. Steps~2 and~3 show why $t_q$ enters twice. Each term
of the current location is a constant plus the \emph{common part}
\[
  w \;=\; z + 2t_{\cu} ,
\]
minus $\kappa_r$ where a counter stands in place of the ruler, as $c_r = z - \kappa_r$. The
number $w$ is large, about three times the old coordinates. But all information is in
differences to the ruler, and in these $w$ cancels.
\Cref{fig:step} shows the result of Steps 2 to 4 for every instruction.

\subparagraph*{Step 2: going to the next location.}
Take $\nop(p)$ at $q$. It contributes $z + 2$ to $z'$, $c_r + 2$ to each $c_r'$, and $z + 3$ to
$t_p'$, each plus $2t_q$. If $q$ is current, the new ruler is $w + 2$ and the new $c_r$ is
$w + 2 - \kappa_r$, so $\kappa_r$ is unchanged, and $t_p$ becomes $w + 3$. Of the constant $3$,
two units match the growth of the ruler and one puts $p$ at position $1$. The constant $2$ of the ruler and the counters is there so that Step~3 can count by leaving it out. Another location $q'$
contributes at most $z + 3 + 2t_{q'} \leq w + 3 - 2g$ to any location coordinate (for a test this uses $c_r \leq z$, see Step~4), so all other locations are at $1 - 2g$ or below. Thus a lead of $g$
becomes a lead of at least $2g$. This is one reason why $t_q$ enters twice. No location contributes more than $z + 2$ to $z'$ or more than $c_r + 2$ to $c_r'$, each plus
its $2t_q$, so these terms of a $\nop$ win at every positive lead.

\subparagraph*{Step 3: counting.}
An $\add(r, p)$ is a $\nop$ that contributes $c_r + 0$ instead of $c_r + 2$ to $c_r'$, so
$\kappa_r$ grows by $2$. A $\sub(r, p)$ does the reverse. It contributes $z + 0$ to
$z'$ and $c_{\bar r} + 0$ to the other counter $c_{\bar r}'$, so $\kappa_r$ shrinks by $2$ and
$\kappa_{\bar r}$ is unchanged. Both instructions need a lead larger than $1$, because a
term with $+0$ competes with the terms with $+2$ of other locations, and is sure to win only if
$2g > 2$. This is the other reason why $t_q$ enters twice: with $t_q$ in place of $2t_q$ the
condition would be $g > 2$, and a lead of $2$ would not suffice. A $\sub$ even needs a lead of $2$.
Its new ruler is only $w$, so the new current location is at $3$
and the others are at $3 - 2g$ or below, which is $-1$ or below only for $g \geq 2$.

\subparagraph*{Step 4: the zero test.}
A $\test(r, q_0, q_+)$ at $q$ treats the ruler and the counters like a $\nop$, and it contributes
$c_r + 3$ to $t_{q_0}'$ and $z + 2$ to $t_{q_+}'$. These are the lengths $c_r + 1$ and $z$ of the two flags $B \cdot C$ and $Z$ of the
introduction, each with the constant $2$ of a $\nop$ added. Relative to the new ruler $w + 2$,
they put $q_0$ at $1 - \kappa_r$ and $q_+$ at $0$. As $\kappa_r = 2v_r$, the target $q_0$ wins
against $q_+$ by $1$ if $v_r = 0$ and loses by $1$ or more otherwise. This is why the counter is stored as $2v_r$ and not as $v_r$,
which would give equal positions at $v_r = 1$. The counter is shorter than the
ruler, and not longer, for a different reason. A test at a location $q'$ that is not current contributes $c_r + 3 + 2t_{q'}$ as well. As $c_r \leq z$, this is at most the bound $z + 3 + 2t_{q'}$ of Step~2. For a counter longer than the ruler, $c_r - z = 2v_r$ would be unbounded, and no fixed lead would suffice against it.

After a test, the target $q_+$ is at position $0$ in both cases. If it is the new current
location, it is not at $1$ or above, and if it is not, it is not at $-1$ or below. This is the exception
to \eqref{eq:goal}, and the lead after a test can be as small as $1$. This exception is why we assumed in
\cref{sec:programs} that a test target has a $\nop$ and that $h$ is not a test target. A $\nop$
needs only a positive lead and restores a lead of $2$
before the next $\add$, $\sub$ or $\test$. A test needs a lead larger than $1$ as well, but only because of the errors to come. At lead $g$
a winner $q_+$ is only $2g - 1$ ahead of the other locations. This is $1$ at $g = 1$ and less than $g$ as soon as $g < 1$, so a lead slightly below $1$ would shrink further with every test. Finally, ``above the ruler'' is
read as ``current'' only for locations that are not test targets, such as $h$. This excludes
$q_0$ as well, which may be the $q_+$ of another test.

The four steps give the following map.

\begin{definition}[The map of a machine]\label{def:machine}
The max-plus map $F$ of $M$ has the coordinates $z$, $c_1$, $c_2$ and $t_q$ for $q \in \Lambda$.
Every location $q$ contributes the following terms, each plus $2t_q$, and every coordinate is the
maximum of the terms it receives. Here $\bar r$ is the counter other than $r$, and a $\nop$ contributes $c_r + 2$ to both counters.
\begin{center}
\upshape
\begin{tabular}{@{}l@{\qquad}c@{\qquad}c@{\qquad}c@{\qquad}l@{}}
\toprule
instruction at $q$ & to $z'$ & to $c_r'$ & to $c_{\bar r}'$ & to its targets \\
\midrule
$\nop(p)$ & $z + 2$ & $c_r + 2$ & $c_{\bar r} + 2$ & $z + 3$ to $t_p'$ \\
$\add(r, p)$ & $z + 2$ & $c_r$ & $c_{\bar r} + 2$ & $z + 3$ to $t_p'$ \\
$\sub(r, p)$ & $z$ & $c_r + 2$ & $c_{\bar r}$ & $z + 3$ to $t_p'$ \\
$\test(r, q_0, q_+)$ & $z + 2$ & $c_r + 2$ & $c_{\bar r} + 2$ &
  $c_r + 3$ to $t_{q_0}'$, \ $z + 2$ to $t_{q_+}'$ \\
\bottomrule
\end{tabular}
\end{center}
The \emph{initial point} for a configuration
$(q; v_1, v_2)$ is, with $N = 2\max(v_1, v_2) + 1$ so that all coordinates are non-negative integers,
\[
  z = N, \qquad c_r = N - 2v_r, \qquad
  t_{q} = N + 1, \qquad t_p = N - 1 \ \ (p \neq q),
\]
that is, $\kappa_r = 2v_r$, the location $q$ at position $1$ and all others at position $-1$.
\formal{Prog.maxPlusMap}
\end{definition}

In the lift $G$ of \cref{def:lift}, a term $y + d + 2t_q$ becomes the monomial
$b^d\, Y\, T_q^2$. For example, $G_Z = \bigl( Z \sum_{q} b^{d_q} T_q^2 \bigr)^2$, where
$d_q \in \{0, 2\}$ is the constant that $q$ contributes to $z'$.

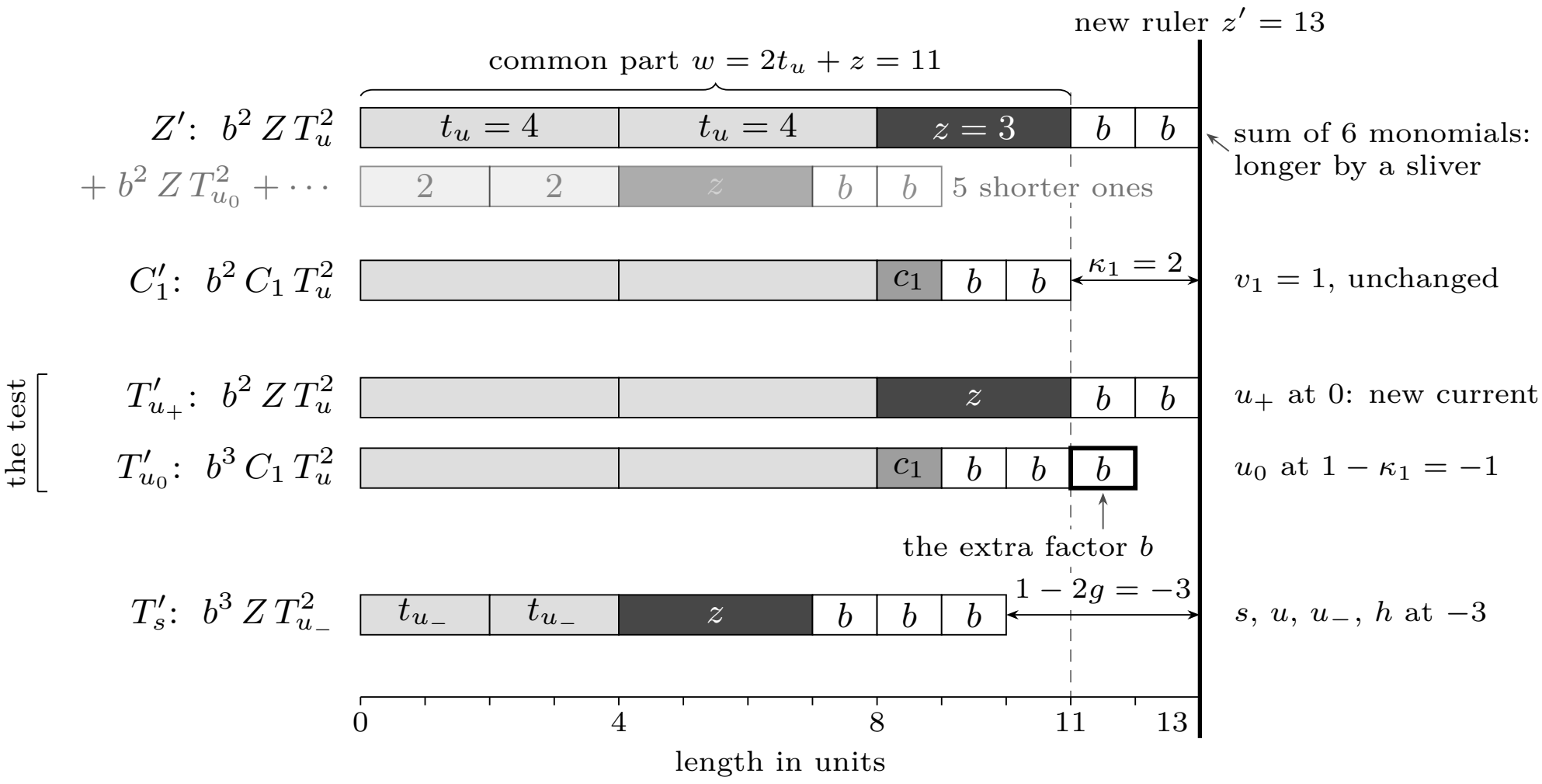
\begin{figure}[!ht]
\centering
\begin{tikzpicture}[x=0.55cm, y=1cm, font=\footnotesize, line width=0.35pt,
  loc/.style={fill=black!13, draw=black},
  rul/.style={fill=black!72, draw=black, text=white},
  cnt/.style={fill=black!38, draw=black},
  uni/.style={fill=white, draw=black},
  note/.style={font=\scriptsize, inner sep=1pt},
  wnote/.style={note, fill=white, inner sep=1.5pt},
  tip/.style={{Stealth[length=3pt]}-{Stealth[length=3pt]}}]
  \newcommand{\seg}[5]{\draw[#4] (#1,#3-0.17) rectangle node[inner sep=0pt]{#5} (#1+#2,#3+0.17);}
  \newcommand{\units}[3]{\foreach \i in {1,...,#2}{\draw[uni] (#1+\i-1,#3-0.17) rectangle node[inner sep=0pt]{$b$} (#1+\i,#3+0.17);}}
  \def\yZ{0} \def\yZo{-0.5} \def\yC{-1.3} \def\yP{-2.3} \def\yN{-2.9} \def\yO{-4.15} \def\yA{-4.85}
  \draw[black!55, densely dashed] (11,0.3) -- (11,\yA);
  \node[above, note] at (13,0.78) {new ruler $z' = 13$};
  \draw[decorate, decoration={brace, amplitude=3pt}] (0,0.27) --
    node[above=4pt, note]{common part $w = 2t_u + z = 11$} (11,0.27);
  \node[left] at (-0.15,\yZ) {$Z'$:\ \ $b^{2}\,Z\,T_u^{2}$};
  \seg{0}{4}{\yZ}{loc}{$t_u = 4$} \seg{4}{4}{\yZ}{loc}{$t_u = 4$} \seg{8}{3}{\yZ}{rul}{$z = 3$} \units{11}{2}{\yZ}
  \node[right, note, align=left] (sl) at (13.45,\yZ-0.2) {sum of $6$ monomials:\\longer by a sliver};
  \draw[-{Stealth[length=3pt]}, black!70] (sl.west) -- (13.1,\yZ-0.05);
  \node[left, text=black!55] at (-0.15,\yZo) {$+\; b^{2}\,Z\,T_{u_0}^{2} + \cdots$};
  \begin{scope}[opacity=0.45]
  \seg{0}{2}{\yZo}{loc}{$2$} \seg{2}{2}{\yZo}{loc}{$2$} \seg{4}{3}{\yZo}{rul}{$z$} \units{7}{2}{\yZo}
  \end{scope}
  \node[right, wnote, text=black!55] at (9.05,\yZo) {$5$ shorter ones};
  \node[left] at (-0.15,\yC) {$C_1'$:\ \ $b^{2}\,C_1\,T_u^{2}$};
  \seg{0}{4}{\yC}{loc}{} \seg{4}{4}{\yC}{loc}{} \seg{8}{1}{\yC}{cnt}{$c_1$} \units{9}{2}{\yC}
  \draw[tip] (11,\yC) -- node[above=0pt, note]{$\kappa_1 = 2$} (13,\yC);
  \node[right, note] at (13.45,\yC) {$v_1 = 1$, unchanged};
  \node[left] at (-0.15,\yP) {$T_{u_+}'$:\ \ $b^{2}\,Z\,T_u^{2}$};
  \seg{0}{4}{\yP}{loc}{} \seg{4}{4}{\yP}{loc}{} \seg{8}{3}{\yP}{rul}{$z$} \units{11}{2}{\yP}
  \node[right, note] at (13.45,\yP) {$u_+$ at $0$: new current};
  \node[left] at (-0.15,\yN) {$T_{u_0}'$:\ \ $b^{3}\,C_1\,T_u^{2}$};
  \seg{0}{4}{\yN}{loc}{} \seg{4}{4}{\yN}{loc}{} \seg{8}{1}{\yN}{cnt}{$c_1$} \units{9}{2}{\yN}
  \draw[uni, line width=1.1pt] (11,\yN-0.17) rectangle node[inner sep=0pt]{$b$} (12,\yN+0.17);
  \node[right, note] at (13.45,\yN) {$u_0$ at $1 - \kappa_1 = -1$};
  \draw[-{Stealth[length=3pt]}, black!70] (11.5,\yN-0.52) node[below left, wnote, text=black, xshift=14pt] {the extra factor $b$} -- (11.5,\yN-0.21);
  \node[note, rotate=90] at (-5.35,0.5*\yP+0.5*\yN) {the test};
  \draw (-5.0,\yP+0.2) -- (-4.85,\yP+0.2) (-5.0,\yN-0.2) -- (-4.85,\yN-0.2) (-5.0,\yP+0.2) -- (-5.0,\yN-0.2);
  \node[left] at (-0.15,\yO) {$T_{s}'$:\ \ $b^{3}\,Z\,T_{u_-}^{2}$};
  \seg{0}{2}{\yO}{loc}{$t_{u_-}$} \seg{2}{2}{\yO}{loc}{$t_{u_-}$} \seg{4}{3}{\yO}{rul}{$z$} \units{7}{3}{\yO}
  \draw[tip] (10,\yO) -- (13,\yO);
  \node[wnote, above] at (11.5,\yO+0.04) {$1 - 2g = -3$};
  \node[right, note] at (13.45,\yO) {$s$, $u$, $u_-$, $h$ at $-3$};
  \draw[black, line width=1pt] (13,0.75) -- (13,\yA-0.35);
  \draw (0,\yA) -- (13,\yA);
  \foreach \x in {0,...,13} \draw (\x,\yA) -- (\x,\yA-0.07);
  \foreach \x in {0,4,8,11} \node[below, note] at (\x,\yA-0.09) {$\x$};
  \node[below left, note] at (12.9,\yA-0.09) {$13$};
  \node[below, note] at (6.5,\yA-0.42) {length in units};
\end{tikzpicture}
\caption{The first step of the running example from $(u; 1, 0)$, drawn as lengths. The initial
point is $z = 3$, $c_1 = 1$, $c_2 = 3$, $t_u = 4$ and $t_q = 2$ for the other locations. Each row is the longest monomial of a new coordinate before squaring. A product of integers is a row
of bars laid end to end. A sum is as long as its longest monomial, up to a sliver. For the base $B = 6^{20}$ of \cref{thm:program} it is less than $1/20$ of a unit, thinner than the line that
marks the new ruler. Every row of the current location $u$ begins with $2t_u$, then comes the
ruler or a counter, then a constant, so the rows differ only in their last few units. The test
compares the counter, with $b^3$, and the ruler, with $b^2$. Here $v_1 = 1$ and the ruler is longer. Squaring every coordinate together with the unit $b$ does not change the picture.}
\label{fig:bars}
\end{figure}

\subparagraph*{The running example.}
\Cref{fig:bars} shows the first step of the running example, with the monomials of the lift on
the left and their lengths as bars.

\subsection{The simulation survives a small total error}\label{sec:invariant}

\Cref{fig:step} puts Steps 2 to 4 side by side. In the exact orbit the lead is $2$ at the start,
at least $1$ after a test, and at least $2g$ after every other step. As a test target has a
$\nop$, the lead is $2$ or more whenever an $\add$, $\sub$ or $\test$ is executed. So the terms of the
current location win every maximum in $z'$, in $c_r'$ and for the new current location, as Step~1
assumed, and \eqref{eq:goal} holds, with the exception after a test. (A target $q_0$ that loses its test
may get a larger term from another location, but it still lands at $-1$ or below.) \Cref{fig:step}, read with errors, gives the simulation for pseudo-orbits.

\begin{proposition}[Simulation with errors]\label{prop:invariant}
Let $(\cu(n); v_1(n), v_2(n))$ be a run of $M$ in which no $\sub$ is executed at counter value $0$, let $0 \leq E < 1/7$, and
let $x(0), x(1), \dots$ be a pseudo-orbit of $F$ with errors $(\varepsilon_n)$ and total error at
most $E$ that starts at the initial point for $(\cu(0); v_1(0), v_2(0))$. Let
$E_n = \varepsilon_0 + \dots + \varepsilon_{n-1}$. Then for every $n$, with $\kappa_r$, the
positions and the leads of \cref{def:positions} taken at the point $x(n)$:
\begin{enumerate}
\item\label{inv:counters} \textup{(counters)} $|\kappa_r - 2v_r(n)| \leq E_n$;
\item\label{inv:gap} \textup{(lead)} the location $\cu(n)$ leads by $1 - E$, and by $2 - 3E$
  unless it is a test target;
\item\label{inv:readout} \textup{(readout)} for every location $p$ that is not a test target,
  $\sigma_p \geq 1 - E$ if $p = \cu(n)$, and $\sigma_p \leq -(1 - 7E)$ otherwise.
\end{enumerate}
In particular, for every $p$ that is not a test target, $\cu(n) = p$ if and only if
$t_p(n) > z(n)$, and $t_p(n) \neq z(n)$.
\formal{Prog.invariant\_pseudoOrbit}
\end{proposition}

\begin{proof}
By induction on $n$. At the start the lead is $2$ and the positions are $\pm 1$. The step is that
of \cref{fig:step} with two changes: in a pseudo-orbit every new value is its $F$-value plus an
error in $[0, \varepsilon_n]$, and claim~\ref{inv:counters} gives $\kappa_r \geq -E_n$, that is, $c_r \leq z + E_n$ in
place of $c_r \leq z$. The terms of the current location still win in $z'$ and $c_r'$, because a $\nop$ or
$\test$ adds $2$ everywhere and needs only a positive lead, while an $\add$ or $\sub$ is
not at a test target and is therefore executed at lead $2 - 3E > 1$. The new $\kappa_r$ is a difference of two new values, so the two errors partly cancel and its error grows by at most $\varepsilon_n$. The key point for the locations is that a
lead compares two new location coordinates, so the error of the new ruler cancels in it. The new
current location is at least at its term, and every other location is at most at its largest
term plus $\varepsilon_n$. A term from a location that is not current is at most
$w + 3 - 2g + E_n$ for the lead $g$ before the step. Only the loser of a test also has a term
from the current location, and here the error of the counter enters. If $v_r = 0$, the winner
$q_0$ has $w + 3 - \kappa_r \geq w + 3 - E_n$ against $w + 2$, and if $v_r \geq 1$, the winner
$q_+$ has $w + 2$ against $w + 3 - \kappa_r \leq w + 1 + E_n$. So the winner is ahead of the
loser by $1 - E_n - \varepsilon_n$ and, as a $\test$ is not at a test target either and so $g > 1$, at least as far ahead of every other
location. With $E_n + \varepsilon_n = E_{n+1} \leq E$, the constants follow line by line:
\begin{center}
\begin{tabular}{@{}l@{\hskip 0.7em}l@{\hskip 0.7em}l@{}}
\toprule
quantity & in one step & hence at every step \\
\midrule
error of $\kappa_r$ & grows by at most $\varepsilon_n$ & $\leq E_n$ \\
lead & $\geq 2g - E$; \ $\test$: $\geq 1 - E$ &
  $\geq 1 - E$; off test targets $\geq 2(1 - E) - E = 2 - 3E$ \\
others & $\leq 1 - 2g + E$; \ $\sub$: $\leq 3 - 2g + E$ &
  $\leq 3 - 2(2 - 3E) + E = -1 + 7E$ \\
\bottomrule
\end{tabular}
\end{center}
The last line is about the positions of the locations that are neither current nor test
targets. A $\sub$ is the worst case, as it is executed at lead $2 - 3E$, and every other step gives
at most $1 - 2(1 - E) + E = -1 + 3E$. The bound $-1 + 7E$ is below the ruler because $E < 1/7$. A new current
location that is not a test target is at its exact position, $1$ or $3$, up to $\varepsilon_n$.
\end{proof}

The table also shows why the doubled $t_q$ does not amplify errors as in \cref{ex:stretch}.
The error of a counter grows by at most $\varepsilon_n$ per step. This is the only place where
errors accumulate, and it is why their sum must be small. A step turns a lead $g$ into a lead of
at least $2g - E$, so the error of a lead is doubled with the lead, which is where $3E$ and $7E$
come from. But the proof needs only lower bounds on leads, and $2g - E > g$ whenever $g > E$.
Moreover, no lead enters a counter, and a test sets the lead to $1$, up to the error of the
counter and one new error, whatever the lead was before. The constant $1/7$ is not optimized.

\section{The main theorem}\label{sec:main}

We first state the simulation for the polynomial map of a machine, and then derive
\cref{thm:main} and \cref{cor:undecidable} from it.

\begin{theorem}[Simulation by a polynomial map]\label{thm:program}
Let $M$ be a machine as in \cref{sec:programs} with locations $\Lambda$, let
$m = \max(|\Lambda|, 2)$ and $B = m^{20}$, and let $G$ be the lift of its max-plus map. For a configuration $(q; v_1, v_2)$
whose run executes no $\sub$ at counter value $0$ let $N = 2\max(v_1, v_2) + 1$ and take the orbit of $G$ from the point
\[
  b = B, \qquad Z = B^{N}, \qquad C_r = B^{N - 2v_r}, \qquad
  T_{q} = B^{N+1}, \qquad T_p = B^{N-1} \ \ (p \neq q).
\]
Then for every location $p$ that is not a test target and every $n$, the machine is at $p$ after
$n$ steps if and only if $T_p(n) > Z(n)$. Moreover, $T_p(n) \neq Z(n)$. The map $G$ has degree
at most $12$ and coefficients in $\{0, 1, 2\}$.
\formal{Prog.loc\_eq\_iff}
\end{theorem}

\begin{proof}
The two targets of a $\test$ are distinct, so every coordinate of $F$ receives at most one term
from each location, and at most $m$ terms in all. By \cref{prop:lift} the lengths of the orbit
therefore form a pseudo-orbit of $F$ with total error $2 \log_B m = 1/10$, which is less than
$1/7$ (any exponent above $14$ in place of $20$ would do). This pseudo-orbit
starts at the initial point of \cref{def:machine}, because $\len_0(B^e) = e$. Hence \cref{prop:invariant} applies, and its last statement carries over from lengths to integers
because $\len_n$ is strictly increasing. For the degree, every monomial of $L_i$ is
$b^d\, Y\, T_q^2$ with $d \leq 3$ and $Y \in \{Z, C_1, C_2\}$, of degree at most $6$, so $L_i^2$ has degree at most $12$. Every monomial of $L_i$ has coefficient $1$, and the monomials of one coordinate contain different $T_q^2$. Therefore every monomial of the square $L_i^2$ comes from one pair of locations and has coefficient $1$ or~$2$.
\end{proof}

\begin{proof}[Proof of \cref{thm:main}]
Bring $M$ into the form of \cref{sec:programs}. Its run from $c$ executes no $\sub$ at counter value $0$, because a $\sub$ is reached only through the target $q_+$ of a test. Take the lift $G$ of its max-plus map and the
initial point of \cref{thm:program}, and take $T_h$ and $Z$ as the coordinates $i$ and $j$. The location $h$
is not a test target, the machine halts if and only if it reaches $h$, and it never leaves $h$.
The degree is exactly $12$ because of the monomial $b^6 Z^2 T_h^4$ of $G_{T_h}$.
\end{proof}

The proof gives two more facts about the orbit of \cref{thm:main}, which we use below. By
\cref{thm:program}, $X_i(n) \neq X_j(n)$ for all $n$. And as the machine never leaves $h$, if it
halts from $c$ then $X_i(n) > X_j(n)$ for all sufficiently large $n$.

\begin{proof}[Proof of \cref{cor:undecidable}]
Apply \cref{thm:main} to a fixed machine whose halting problem is undecidable. Then the map $G$
and the coordinates $i, j$ are fixed, and the initial point is computable from the configuration.
This gives Comparison. For Halting, the loop halts on $X(0)$ if and
only if $X_j(n) \leq X_i(n)$ for some $n$, and this is the same as $X_i(n) > X_j(n)$ for some $n$
because the two coordinates are never equal. For Positivity, add a coordinate $D$
with $D' = G_j - G_i$ and $D(0) = X_j(0) - X_i(0)$. Then $D(n) = X_j(n) - X_i(n)$ for all $n$, so
$D(n) \geq 0$ for all $n$ if and only if the machine does not halt.
\end{proof}

\subparagraph*{Strict and ultimate positivity.}
As $D(n)$ is never zero, Positivity is also undecidable with $> 0$ in place of $\geq 0$.
With the opposite sign, $D(n)$ is positive for all large $n$ if the machine halts and negative
for all $n$ otherwise, so \emph{Ultimate Positivity}, with ``for all sufficiently large $n$'' in
place of ``for all $n$'', is undecidable as well.
\formal{exists\_polynomial\_map\_ultimate\_positivity\_undecidable}

\subparagraph*{Completeness.}
Comparison and Halting ask whether some step $n$ has a decidable property, so they are in
$\Sigma^0_1$, and Positivity is in $\Pi^0_1$. As the reductions above are computable and the halting problem of two-counter machines is
$\Sigma^0_1$-complete, Comparison and Halting are $\Sigma^0_1$-complete and Positivity is $\Pi^0_1$-complete.
\formal{exists\_polynomial\_map\_positivity\_pi01\_complete}

\subparagraph*{Homogeneous maps.}
The map $G$ is not homogeneous, because the unit is squared while the other coordinates have
degree up to $12$. We store the unit as a ratio $b = Z/U$ of the ruler and a new coordinate $U$. For the coordinates $Y$ of $G$ other than $b$ let
\[
  \Phi_Y = U^3\, L_Y\bigl(X, \tfrac{Z}{U}\bigr), \qquad
  \Phi_U = \tfrac{U}{Z}\, \Phi_Z = U^2 \sum_{q \in \Lambda} Z^{d_q}\, U^{2 - d_q}\, T_q^2, \qquad
  H = \bigl( (\Phi_Y^2)_Y,\; \Phi_U^2 \bigr),
\]
where $d_q \in \{0, 2\}$ is the constant that $q$ contributes to $z'$. The factor $U/Z$ in
$\Phi_U$ makes the new ratio $\Phi_Z^2 / \Phi_U^2 = (Z/U)^2$, so the ratio is squared at every
step, as $b$ is. The map $H$ is a homogeneous polynomial map of
degree $12$ with coefficients in $\{0, 1, 2\}$, because every monomial of $L_Y$ has degree $3$
in $X$ and degree at most $3$ in $b$. Start $H$ at the initial point of \cref{thm:program} with the unit replaced by
$U = Z(0)/B = B^{N-1}$. By induction, the orbit of $H$ is the orbit of $G$ up to positive
factors $f_n$. At step $n$ its coordinate $Y$ is $f_n\, Y(n)$ and its coordinate $U$ is
$f_n\, Z(n)/b(n)$. Hence all comparisons are the same, and Comparison and Positivity are undecidable for homogeneous maps as well.
\formal{Prog.hom\_orbit\_bridge}

\subparagraph*{Degree two.}
A map that is a composition $Q_4 \circ Q_3 \circ Q_2 \circ Q_1$ of four quadratic maps is
simulated by the quadratic map
$(Y_0, Y_1, Y_2, Y_3) \mapsto (Q_4(Y_3), Q_1(Y_0), Q_2(Y_1), Q_3(Y_2))$, which runs the four
stages as a pipeline. Started at $(X, Q_1(X), Q_2 Q_1(X), Q_3 Q_2 Q_1(X))$, its first block takes the value $X$ once and then every later point of the orbit four times. The map $Z^4 \cdot H$, of degree $16 = 2^4$, has the
orbits of $H$ up to positive factors as long as $Z$ is positive, and it is such a composition,
with coefficients in $\{0, 1\}$: products of two variables, then sums of products, then
products, then squares. For Positivity the difference coordinate is a difference of two squares
in the last stage, with coefficients in $\{-1, 0, 1\}$. Thus Comparison and Positivity are also undecidable for homogeneous maps of degree~$2$.
\formal{exists\_quadratic\_map\_positivity\_undecidable}

\section{Related work and open questions}\label{sec:related}

\subparagraph*{Linear and polynomial loops.}
For linear maps the Skolem and Positivity problems are long-standing
problems~\cite{OuaknineWorrell2015survey} (for the announcements of December 2026 see the
introduction), and no natural question about the orbit of a single initial
point under a single linear map is known to be undecidable~\cite{KarimovEtAl2025}. For
polynomial maps, the Skolem problem is open and PSPACE-hard~\cite{ClementeEtAl2023}, and
reachability of a given point is at least as hard as the Skolem problem for linear
recurrences~\cite{StrongInvariants2024}. Some questions are decidable: whether a polynomial
equation holds along the whole orbit~\cite{MullerOlmSeidl2004,BenediktEtAl2017}, and, for
triangular weakly non-linear loops, termination on a given input~\cite{HarkFrohnGiesl2020}.
Checking a given polynomial inequality invariant generalizes Positivity for linear
recurrences~\cite{AitElManssourEtAl2024,BayarmagnaiEtAl2024}. By \cref{cor:undecidable} this check is
undecidable for polynomial loops, even for a linear inequality and a given initial point.

Undecidability was known in settings that offer more than the orbit of one point under one
polynomial map on finitely many coordinates: for termination on all integer inputs with a
polynomial guard, by Hilbert's tenth problem~\cite{XiaZhang2010}; for the orbit of a subvariety
under a fixed quadratic map meeting a given closed set~\cite{Bell2026}; for loops with several
guarded updates~\cite{Tiwari2004} or one piecewise linear
update~\cite{BenAmramGenaimMasud2012}; and for polynomial maps on infinitely many
coordinates~\cite{Gwon2025}.

\subparagraph*{Computation by dynamical systems.}
For the simulations of machines by iterated maps and by flows mentioned in the introduction
see the survey~\cite{BlondelTsitsiklis2000}, and~\cite{Hainry2008} for undecidability results
derived from such simulations in continuous time. Closest to our setting is the work of Bournez. It is shown in~\cite{Bournez2026} that no fixed polynomial map can round uniformly or
switch phases exactly, and that every primitive recursive function is nevertheless computed by
iterating a fixed polynomial map, one for each function, when a sufficiently small step size is
supplied in the initial point. The paper~\cite{Bournez2026Euler} does the same for Turing machines that halt
on all inputs, with a precision parameter in place of the step size. In both, the precision is fixed at the start from a bound on the computation, so
no undecidability follows for the orbit of a given initial point. In our construction the unit of
length grows along the orbit, and nothing is rounded, as the only readout is a comparison.

A recent preprint~\cite{AgarwalThakkar2025} on cost register automata states that the convergence
of $\sum_n g(p^n(x_0))$ is undecidable for polynomial $p$ and $g$. The proof uses a simulation
statement, for which it refers to classical
constructions in analogue computation: for every Turing machine and input there are a polynomial
map $p$ and rational points $x_0$ and $y$ such that the orbit of $x_0$ equals $y$ from some step
on if the machine halts, and keeps distance at least $1$ from $y$ otherwise. With computable $p$,
$x_0$ and $y$ this would make the Skolem problem and reachability undecidable for polynomial
maps over $\Q$, which~\cite{ClementeEtAl2023,StrongInvariants2024} treat as open. We could not
find such a construction in discrete time.

\subparagraph*{Tropical mathematics.}
The passage from $(+, \cdot)$ to $(\max, +)$ by logarithms is the Maslov
dequantization~\cite{Litvinov2007,Viro2001}. Usually the base of the logarithm tends to infinity
and the correspondence becomes exact in the limit. For a fixed base, the known bound on the
distance between the orbits of a rational map and of its tropical counterpart grows with the
number of steps~\cite{Kato2009}.
Instead of taking a limit, we make the base of the logarithm, our unit $b$, a coordinate that grows along the orbit.

\subparagraph*{Open questions.}
Our construction reads the machine off a comparison. Whether a coordinate can be forced to
\emph{vanish} exactly when a machine halts is a different question, namely the Skolem problem for
polynomial maps. Since the degree can be reduced to $2$, the interesting parameter is the
\emph{number of coordinates}. Our maps have a
coordinate for every location of a universal machine, and we do not know how few coordinates
suffice for undecidability.

\section*{Use of AI}
This paper was produced with extensive use of AI systems. The author posed the question, directed
the work, chose among the approaches and decided how the proof is presented. AI agents (Claude by
Anthropic) searched for the construction, worked out the proof, wrote the Lean formalization,
drew the figures and drafted the text. Further agents (Claude, and Gemini by Google) reviewed the
drafts and recomputed the examples and constants. The correctness of the results does not rest on
these systems: every statement that carries a Lean name is checked by Lean.

\bibliography{refs}
\end{document}